\documentclass{article}
\usepackage{spconf,amsmath,graphicx,hyperref}
\usepackage{tabularx}
\usepackage{booktabs}
\usepackage{color}
\usepackage{amssymb}
\usepackage{enumitem}
\ninept

\title{
Towards Scalable Speech Quality Assessment with Natural Language Reasoning and Descriptions 
}
\name{\begin{tabular}{@{}c@{}}
Yijie Li$^{1,2}$, Xinyu Liang$^{2}$, Pol Grau Jurado$^{2}$,
Fredrik Cumlin$^{1,2}$,\\
Christoffer Ottersten$^{2}$, Victor Ungureanu$^{3}$,
Christian Sch\"{u}ldt$^{3}$, Saikat Chatterjee$^{1}$
\end{tabular}}
\address{
$^{1}$KTH Royal Institute of Technology
\qquad
$^{2}$Lorex Labs AB
\qquad
$^{3}$Google LLC
}
\begin{document}
%
\maketitle
\begin{abstract}
Descriptive speech quality assessment (SQA) bridges numerical ratings with natural-language reasoning but is severely constrained by the cost of human annotation. To overcome this scalability limit, we introduce an automated dataset construction framework, leveraging controlled synthetic degradations, multi-dimensional pseudo-labeling via pretrained SQA models, and LLM-driven text generation. Using this framework, we create AutoSQA-1k, a 1,000-hour multilingual dataset comprising 246k speech clips. We validate this dataset by fine-tuning a large audio language model and compare it against the human-annotated QualiSpeech baseline. Results show that training on AutoSQA-1k yields absolute Pearson correlation coefficient (PCC) gains of 0.055 to 0.312 across six unseen human-rated datasets. Further, our experiments suggest improvement in noise and distortion detection, as well as interval of occurrence.
\end{abstract}
\section{Introduction}
\label{sec:intro}

Speech quality assessment (SQA) is the task of assigning quality ratings to speech clips. Subjective SQA, in which human listeners evaluate clips to produce metrics such as a mean opinion score (MOS), remains the gold standard; however, it is both costly and time-consuming. Various objective SQA models have therefore been developed to automate this process and approximate human perception. Objective SQA methods can be intrusive or non-intrusive. Intrusive metrics such as PESQ and ViSQOL \cite{pesq, visqol} require a paired clean reference signal, whereas non-intrusive models evaluate the input signal alone. Given that reference signals are not always available in practice, non-intrusive metrics have become the dominant approach \cite{dnsmos, cumlin2024dnsmos, nisqa, distillmos, saeki2022utmos}. However, a major limitation of these predictors is that they only output numerical scores, offering no explanatory reasoning or context for their assessments.

The recent development of large audio language models (LALMs) has made descriptive SQA possible, allowing models to provide natural-language reasoning alongside numerical quality ratings. Three notable works have pioneered this direction: ALLD \cite{alld}, which generates descriptive assessments from human-annotated multi-dimensional ratings; QualiSpeech \cite{qualispeech}, which pairs multi-dimensional ratings with human-refined diagnostic descriptions; and SpeechLLM-as-Judges \cite{speecheval}, which extends descriptive SQA to a multilingual and multi-task setting. Despite their differences, these datasets rely on human perceptual annotations as the foundation of their quality labels. While such human-in-the-loop (HITL) annotation provides valuable subjective supervision, its high cost introduces two scalability bottlenecks. First, dataset scale is limited: annotating each clip requires listeners to hear the speech and evaluate multiple perceptual dimensions, often together with additional diagnostic information or description verification. Consequently, existing descriptive-SQA datasets contain only tens of thousands of clips, limiting the diversity of conditions represented during training. Second, the reliability of per-clip ratings can be constrained by the annotation budget: obtaining multiple independent judgments for every quality dimension substantially increases annotation cost. QualiSpeech, for example, assigns only one listener to each clip, such that its numerical ratings represent individual judgments rather than estimates averaged over a listener population.

In this work, we address these limitations with a scalable descriptive-SQA dataset construction framework based on controlled degradations and pretrained expert models. Human involvement is limited to reviewing few-shot exemplars and performing sampling based quality checks, rather than annotating every clip. This substantially reduces annotation cost while preserving effective supervision at scale.

To summarize, our contributions are:
\begin{enumerate}[nolistsep]
    \item We propose a scalable framework for constructing descriptive-SQA data that combines controlled degradation simulation, pretrained SQA models for multi-dimensional pseudo-labeling, and LLM-based generation of natural-language quality reasoning and descriptions\footnote{Available at \url{https://github.com/LorexLabs/AutoSQA}.}.
    
    \item Using the proposed framework, we introduce \textbf{AutoSQA-1k}\footnote{The dataset can be found at \url{https://huggingface.co/datasets/Lorex-Labs/AutoSQA-1k}.}, a 1,000-hour multilingual descriptive-SQA dataset containing 246k speech clips across four languages, with multi-dimensional quality ratings, degradation metadata, and natural-language descriptions.
    
    \item We validate \textbf{AutoSQA-1k} by training an LALM for descriptive SQA and evaluating its quality prediction, degradation recognition, and description generation. In particular, training on AutoSQA-1k consistently improves overall-quality prediction over training on the human-annotated QualiSpeech dataset across six unseen human-rated SQA test sets.
\end{enumerate}

\section{Methodology}
\label{sec:method}

\begin{figure*}[t]
    \centering
    \includegraphics[width=\textwidth]{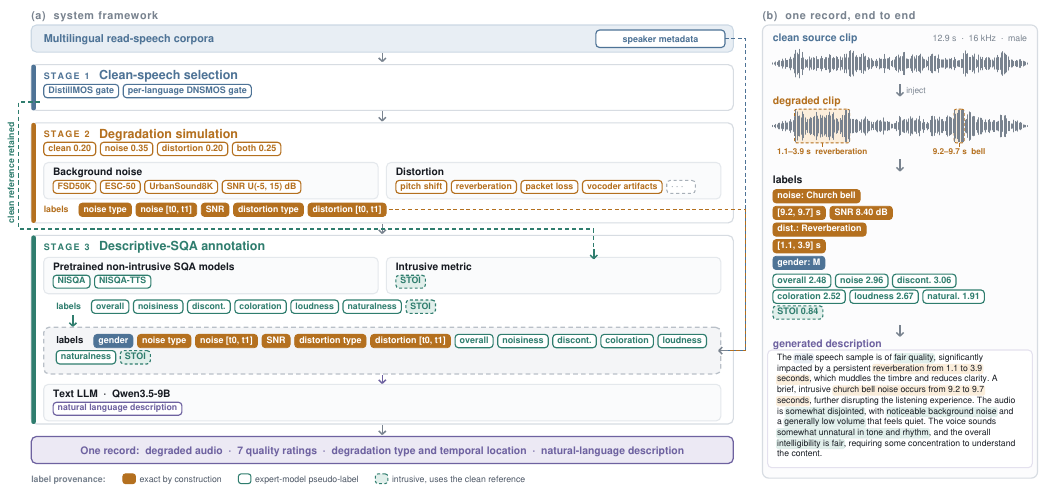}
    \caption{Overview of the AutoSQA-1k construction framework. (a) Clean speech is subjected to controlled degradations, labeled by pretrained expert models, and verbalized by a text LLM. (b) An example record, showing how one clip is carried through the framework.}
    \label{fig:pipeline}
\end{figure*}

We consider the problem of constructing descriptive-SQA supervision at scale without per-clip human annotation. For a degraded speech clip $\mathbf{x}$, we represent its annotation as $\mathcal{Y}\triangleq(\mathbf{r},\mathcal{S},\mathcal{T})$, where $\mathbf{r}\in\mathbb{R}^{K}$ contains $K$ quality ratings, $\mathcal{S}$ contains structured degradation information, including degradation type and temporal location, and $\mathcal{T}$ is a natural-language description of the perceived speech quality. A descriptive-SQA dataset is then written as $\mathcal{D} =\{(\mathbf{x}_n,\mathcal{Y}_n)\}_{n=1}^{N} =\{(\mathbf{x}_n,(\mathbf{r}_n,\mathcal{S}_n,\mathcal{T}_n))\}_{n=1}^{N}$.

\subsection{Dataset construction framework}

As illustrated in Fig.~\ref{fig:pipeline}, our dataset construction framework consists of three stages: selecting high-quality clean speech, applying controlled degradations, and generating descriptive-SQA annotations using pretrained expert models and a text LLM.

\subsubsection{Selection of clean speech clips}
\label{ssec:source}

We first construct a pool of high-quality clean speech from LibriSpeech \cite{librispeech} and Multilingual LibriSpeech (MLS) \cite{mls}. LibriSpeech provides English speech, while English, German, French, and Spanish utterances are selected from MLS. To reduce the inclusion of noisy or distorted source clips, we jointly filter the data using two non-intrusive SQA predictors, DistillMOS \cite{distillmos} and DNSMOS \cite{dnsmos}. Clips with a DistillMOS score below 4.0 or a DNSMOS score below 3.4 are removed. After filtering, we retain 250 hr from LibriSpeech, 250 hr of English speech from MLS, and 500 hr from MLS distributed evenly across German, French, and Spanish.

\subsubsection{Simulating degradations}
\label{ssec:degradation}

For each clean speech clip, we sample one of four conditions: no degradation, background noise only, distortion only, or both background noise and distortion, with probabilities 0.20, 0.35, 0.20, and 0.25, respectively. These probabilities were chosen empirically to obtain a diverse distribution of degradation scenarios.

\noindent\textbf{Background noise.} Background noises are drawn with equal probability from FSD50K \cite{fsd50k}, ESC-50 \cite{esc50}, and UrbanSound8K \cite{urbansound8k}. Their labels are mapped to the AudioSet ontology \cite{audioset} to obtain a unified set of noise classes. Noise clips containing speech are excluded based on the source metadata to avoid introducing additional speakers whose presence may not necessarily constitute a quality degradation. The resulting noise pool contains $59{,}565$ clips spanning 208 classes, such as bird chirps, dishes being scrambled, and finger snapping. For each selected noise clip, the onset is sampled uniformly within the speech clip. The noise is played for its original duration and truncated if it extends beyond the end of the speech clip. An SNR is then sampled from $\mathcal{U}(-5,15)$ dB, and the noise is mixed with the speech at the sampled SNR.

\noindent\textbf{Distortion.} For clips assigned a distortion, one of eight distortion families is sampled uniformly. Five correspond to transmission or channel degradations: pitch shift, reverberation, muffling, clipping, and packet loss. The remaining three target artifacts associated with synthetic speech: vocoder artifacts, monotone prosody, and mechanical/electric timbre. For each distortion, the onset is sampled within the speech clip and the duration is determined by the family-specific span shown in Table~\ref{tab:degradation}.

\subsubsection{Automatic descriptive-SQA annotations}
\label{ssec:labeling}

The final stage generates the descriptive-SQA annotations in two steps: multi-dimensional pseudo-labeling and natural-language description generation.

\noindent\textbf{Multi-dimensional pseudo-labeling.}
We use pretrained expert models to obtain $7$ complementary SQA measures $\mathbf{r}$. NISQA \cite{nisqa} predicts overall quality, noisiness, discontinuity, coloration, and loudness; NISQA-TTS \cite{nisqatts} predicts speech naturalness; and STOI \cite{stoi} measures intelligibility. STOI is an intrusive metric and uses the retained clean speech as reference, whereas NISQA and NISQA-TTS are non-intrusive. Together, these expert models output the multi-dimensional perceptual pseudo-labels for each degraded clip.

\noindent\textbf{Natural-language description generation.}
We combine the pseudo-labeled quality ratings $\mathbf{r}$ with the known degradation metadata $\mathcal{S}$ and use a text-only Qwen3.5-9B \cite{qwen35} to generate a natural-language description $\mathcal{T}$ of each clip through few-shot in-context learning. To establish a consistent annotation style, DeepSeek-V4-Pro \cite{deepseekv4} is first used to generate candidate descriptions from the same label information. A small number of representative examples are manually reviewed for faithfulness, coverage of relevant quality attributes, and linguistic fluency, and retained as fixed few-shot demonstrations for Qwen3.5-9B across the entire dataset. The text LLM receives only the pseudo-labels and degradation metadata as clip-specific information and has no access to the audio itself. Numerical quality scores are not stated explicitly in the generated text, while degradation time intervals are included when applicable.

\begin{table}[t]
\centering
\caption{Parameters used for simulated distortions. $l$ denotes the duration of the speech clip.}
\label{tab:degradation}
\footnotesize
\setlength{\tabcolsep}{3.5pt}

\begin{tabularx}{\columnwidth}{@{}l c X@{}}
\toprule
Distortion & Duration & Parameters \\
\midrule
Pitch shift
& 0.5--1.0 $l$
& $\pm$1.5--4.0 semitones \\
Reverberation
& 0.2--0.6 $l$
& RT60: 0.8--2.0\,s \\
Muffling
& 0.3--0.8 $l$
& Low-pass cutoff: 0.5--1.5\,kHz \\
Clipping
& 0.1--0.4 $l$
& Threshold: 10th--30th percentile \\
Packet loss
& 0.2--0.5 $l$
& Gilbert--Elliott, $p_{\rm enter}{=}0.05$, $p_{\rm exit}{=}0.5$ \\
Vocoder artifacts
& 0.5--1.0 $l$
& Griffin--Lim, 80 mel bins, 32 iterations \\
Monotone prosody
& 0.5--1.0 $l$
& WORLD, $F_0$ variance $\times 0.4$ \\
Mechanical timbre
& 0.3--0.8 $l$
& 6-bit crush + 50--200\,Hz ring mod., mix 0.5 \\
\bottomrule
\end{tabularx}
\end{table}

\subsection{The AutoSQA-1k Dataset}
\label{ssec:autosqa-1k}


The proposed framework yields AutoSQA-1k, comprising 246,601 clips and 1,000.9 h of speech across four languages, with an average clip duration of 14.6\,s. The source data are carefully chosen to be approximately gender-balanced, with 50.4\% male and 49.6\% female speaker samples. English accounts for half of the corpus, with the remainder evenly distributed across German, French, and Spanish.

AutoSQA-1k is partitioned into training, validation, and test splits following a 90/5/5 ratio containing 221,833, 12,371, and 12,397 clips, respectively. Noise recordings are disjoint across splits to prevent acoustic leakage of specific noise files, while all splits use the same 208-class taxonomy.

\section{Experiments and results}
\label{sec:results}

We evaluate whether AutoSQA-1k provides effective training supervision for descriptive SQA. To this end, we fine-tune the same LALM separately on AutoSQA-1k and the human-annotated QualiSpeech dataset, using an identical training recipe. We compare the resulting models in three aspects: multi-dimensional quality prediction, degradation event recognition, and natural-language description generation. Particular emphasis is placed on generalization to unseen human-rated SQA datasets, which allows us to assess whether the automatically constructed supervision transfers to subjective quality judgments.

\subsection{Experimental Setup}
\label{ssec:setup}

\begin{figure}[t]
    \centering
    \includegraphics[width=\columnwidth]{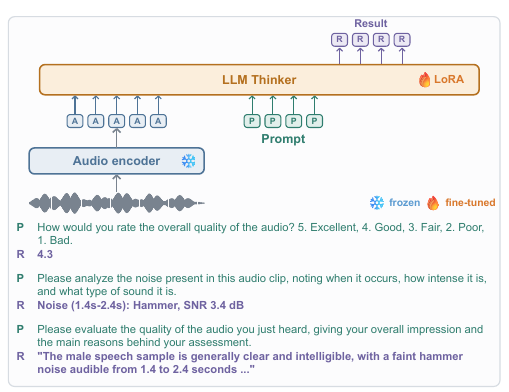}
    \caption{Prompt-based fine-tuning of the LALM. Given the same speech clip, different prompts elicit a quality rating, degradation information, or a natural-language quality description. LoRA is applied to the LLM while the audio encoder remains frozen. Three example prompts and responses are shown.}
    \label{fig:prompts}
\end{figure}

\noindent\textbf{Model and training.}
We use Qwen2.5-Omni-3B \cite{qwenomni} as the base LALM and fine-tune it in two stages, following the training strategy of QualiSpeech \cite{qualispeech}.
As illustrated in Fig.~\ref{fig:prompts}, the model is conditioned on a speech clip $\mathbf{x}$ and a task prompt $P$ to generate a response $R$. The task prompts specify the requested SQA attribute and the expected response format. For AutoSQA-1k, each clip forms ten prompt--response pairs in Stage 1: seven for the perceptual measures in $\mathbf{r}$, one for speaker gender, and two for the noise and distortion annotations in $\mathcal{S}$. Stage 2 introduces the natural-language description $\mathcal{T}$ while replaying the Stage-1 tasks. In training configurations, the audio encoder is frozen and LoRA \cite{lora}, with rank 16 and $\alpha=64$, is applied to all linear layers of the LLM. We train for one epoch with cosine learning-rate decay, using learning rates of $2\times10^{-4}$ and $5\times10^{-5}$ for Stages 1 and 2, respectively. We use AdamW with an effective batch size of 64.

\noindent\textbf{Baseline.}
For comparison, we independently fine-tune the same pretrained base model on QualiSpeech~\cite{qualispeech}. The QualiSpeech-trained model follows the prompts from the original QualiSpeech work, reflecting differences in the available annotation fields. We train on QualiSpeech for five epochs to reach full convergence, and all remaining training configurations, including the adaptation and optimization procedure, are held fixed. Model selection is performed using the corresponding validation set.

\noindent\textbf{Evaluation metrics.}
Our evaluation setup and metrics follow QualiSpeech~\cite{qualispeech}, with the dataset-specific prompts described above. Quality predictions are evaluated using Pearson correlation coefficient (PCC), Spearman rank correlation coefficient (SRCC), and mean absolute error (MAE). Degradation recognition is evaluated using precision, recall, and F1 for event detection, classification accuracy for degradation type, and intersection-over-union (IoU) for temporal localization; speaker gender is evaluated using accuracy.

\subsection{Quality Prediction}


\subsubsection{In-domain agreement with pseudo-labels}

Table~\ref{tab:indomain} shows PCC, SRCC, and MAE on the AutoSQA-1k test set across the seven quality dimensions. The trained LALM achieves high agreement with the pseudo-labels across all dimensions, with naturalness showing the lowest correlation (PCC $0.809$) and the highest MAE ($0.449$). One possible explanation is that the clean speech is drawn from natural recordings in LibriSpeech and MLS, resulting in relatively limited variation in naturalness compared with the other quality dimensions.

We note that the reference labels in this experiment are generated by the pretrained SQA models described in Sec.~\ref{sec:method}, rather than by human listeners. These results therefore measure agreement with the pseudo-labeling models rather than direct agreement with human subjective judgments.

\subsubsection{Generalization to human-rated datasets}

\begin{table}[t]
\centering
\caption{In-domain performance of the AutoSQA-1k-trained LALM on the AutoSQA-1k test set.}
\label{tab:indomain}
\footnotesize
\setlength{\tabcolsep}{3pt}

\begin{tabular}{@{}lccccccc@{}}
\toprule
& Overall & Noise & Discont. & Color. & Loud. & Nat. & Intel. \\
\midrule
PCC  & 0.939 & 0.925 & 0.860 & 0.897 & 0.933 & 0.809 & 0.965 \\
SRCC & 0.936 & 0.927 & 0.859 & 0.898 & 0.932 & 0.801 & 0.969 \\
MAE  & 0.265 & 0.246 & 0.305 & 0.239 & 0.183 & 0.449 & 0.012 \\
\bottomrule
\end{tabular}


\end{table}

\begin{table}[t]
\centering
\caption{Overall-quality PCC on unseen human-rated SQA datasets.}
\label{tab:ood}
\footnotesize
\setlength{\tabcolsep}{3pt}
\begin{tabular}{@{}lcccccc@{}}
\toprule
Trainset & TCD-VoIP & PSTN & P501 & FOR & LIVETALK & BVCC \\
\midrule
QualiSpeech
& 0.508 & 0.582 & 0.764 & 0.679 & 0.634 & 0.505 \\
\textbf{AutoSQA-1k}
& \textbf{0.820} & \textbf{0.730} & \textbf{0.819}
& \textbf{0.788} & \textbf{0.771} & \textbf{0.675} \\
\midrule
$n$ & 384 & 1{,}000 & 240 & 240 & 232 & 1{,}066 \\
\bottomrule
\end{tabular}
\end{table}

To study the generalization performance of quality rating prediction, we evaluate the trained LALMs on six unseen test datasets: TCD-VoIP \cite{tcdvoip}, PSTN \cite{pstn}, NISQA (P501, FOR, LIVETALK) \cite{nisqa}, and BVCC \cite{bvcc}. In Table~\ref{tab:ood}, we compare the LALMs trained on QualiSpeech and AutoSQA-1k using PCC between the predicted and reference overall-quality ratings. As shown, training on AutoSQA-1k improves PCC across all six datasets, with absolute gains ranging from $0.055$ to $0.312$, indicating stronger generalization ability.

\begin{table}[ht]
\centering
\caption{Event recognition performance of the QualiSpeech- and AutoSQA-1k-trained models on both test sets. Within each block, the two models are evaluated on the same clips.}
\label{tab:events2x2}
\footnotesize
\setlength{\tabcolsep}{2.5pt}
\begin{tabular}{@{}lcccccccc@{}}
\toprule
& \multicolumn{4}{c}{Noise} & \multicolumn{4}{c}{Distortion} \\
\cmidrule(lr){2-5}\cmidrule(lr){6-9}
Trainset & P & R & F1 & IoU & P & R & F1 & IoU \\
\midrule
\multicolumn{9}{@{}l}{\textit{QualiSpeech test} ($n=1{,}852$)} \\
QualiSpeech & 0.716 & 0.537 & 0.614 & \textbf{0.820} &
0.723 & \textbf{0.910} & \textbf{0.806} & \textbf{0.762} \\
\textbf{AutoSQA-1k} & \textbf{0.783} & \textbf{0.563} &
\textbf{0.655} & 0.812 & \textbf{0.830} & 0.698 & 0.759 & 0.758 \\
\midrule
\multicolumn{9}{@{}l}{\textit{AutoSQA-1k test} ($n=12{,}397$)} \\
QualiSpeech & 0.954 & 0.836 & 0.891 & 0.438 &
0.531 & 0.792 & 0.636 & 0.555 \\
\textbf{AutoSQA-1k} & \textbf{0.992} & \textbf{0.971} &
\textbf{0.982} & \textbf{0.912} &
\textbf{0.981} & \textbf{0.937} & \textbf{0.958} & \textbf{0.920} \\
\bottomrule
\end{tabular}
\end{table}

\begin{table}[ht]
\centering
\caption{Faithfulness of generated descriptions on the AutoSQA-1k test set. \textit{Direct} compares the LALM's responses to attribute-specific prompts with the reference annotations; \textit{Description} compares labels recovered from its response to the description prompt with the references; and \textit{Self-consistency} compares the recovered labels with the corresponding direct responses.}
\label{tab:faithfulness}
\footnotesize
\setlength{\tabcolsep}{3pt}

\begin{tabular}{@{}lccccccc@{}}
\toprule
PCC & Overall & Noise & Discont. & Color. & Loud. & Nat. & Intel. \\
\midrule
Direct              & 0.939 & 0.925 & 0.860 & 0.897 & 0.933 & 0.809 & 0.965 \\
Description    & 0.882 & 0.801 & 0.736 & 0.751 & 0.821 & 0.667 & 0.786 \\
Self-consistency  & 0.930 & 0.831 & 0.791 & 0.818 & 0.876 & 0.784 & 0.808 \\
\bottomrule
\end{tabular}

\vspace{2pt}
{\footnotesize\textit{(a) Multi-dimensional quality prediction $\mathbf{r}$.}}
\vspace{6pt}

\resizebox{\columnwidth}{!}{%
\begin{tabular}{@{}lccccccccc@{}}
\toprule
& \multicolumn{4}{c}{Noise} & \multicolumn{4}{c}{Distortion} & Gender \\
\cmidrule(lr){2-5}\cmidrule(lr){6-9}\cmidrule(lr){10-10}
& P & R & IoU & Type Acc. & P & R & IoU & Type Acc. & Acc. \\
\midrule
Direct
& 0.992 & 0.971 & 0.912 & 0.437
& 0.981 & 0.937 & 0.920 & 0.992 & 0.988 \\
Description
& 0.979 & 0.895 & 0.909 & 0.379
& 0.975 & 0.763 & 0.910 & 0.974 & 0.982 \\
Self-consistency
& 0.981 & 0.917 & 0.974 & 0.540
& 0.978 & 0.802 & 0.970 & 0.978 & 0.985 \\
\bottomrule
\end{tabular}%
}

\vspace{2pt}
 {\footnotesize\textit{(b) Events $\mathcal{S}$ and speaker gender. 
 }}
\end{table}

\subsection{Degradation Event Recognition}

We next study the accuracy of degradation event prediction. The two LALMs trained on QualiSpeech and AutoSQA-1k are evaluated on both test sets, with the results shown in Table~\ref{tab:events2x2}. The LALM trained on AutoSQA-1k and tested on the AutoSQA-1k test set shows high precision, recall, F1, and IoU for both noise and distortion events. Because the two datasets use different degradation-type label spaces, type accuracy cannot be compared across their test sets. For the AutoSQA-1k-trained model on its own test set, accuracy is $0.992$ for the eight distortion classes and $0.437$ for the 208 noise classes;
speaker-gender accuracy is $0.988$. The lower noise-type accuracy can partly be explained by the larger number of noise classes and the perceptual similarity between some noise types.

On the QualiSpeech test set, the AutoSQA-1k-trained model is competitive on noise events, but has lower recall and thus lower F1 for distortion events. In contrast, on the AutoSQA-1k test set, the QualiSpeech-trained model performs substantially worse across all reported metrics than the AutoSQA-1k-trained model. Overall, the results demonstrate strong in-domain event recognition and competitive transfer to QualiSpeech, although cross-dataset distortion recall remains lower.

\subsection{Faithfulness of Natural-Language Descriptions}

We evaluate label faithfulness by examining whether the LALM's response to the description prompt agrees with the reference annotations and its responses to the corresponding attribute-specific prompts. Following QualiSpeech~\cite{qualispeech}, we prompt DeepSeek-V4-Flash \cite{deepseekv4} to map each description back to discrete quality ratings, degradation labels and time intervals, and speaker gender. Table~\ref{tab:faithfulness} shows generally strong agreement with both the references and direct predictions, although lower reference agreement for description-derived labels and imperfect self-consistency indicate both cross-prompt inconsistencies and potential information loss during description generation or label
recovery.


\section{Conclusions}
\label{sec:conclusions}

In this work, we proposed a scalable framework for constructing descriptive SQA data using controlled degradations, pretrained expert models, and a text LLM. Using this framework, we introduced AutoSQA-1k, a 1,000-hour multilingual dataset with multi-dimensional quality pseudo-labels, degradation metadata, and natural-language descriptions. Experiments show that a fine-tuned LALM learns this supervision reliably and generalizes to unseen human-rated SQA datasets. Compared with QualiSpeech training, AutoSQA-1k improves overall-quality prediction across all six external test sets while supporting strong degradation-event recognition. The generated descriptions also show high consistency with structured predictions. Future work will improve description faithfulness and perceptual-quality modeling.




\clearpage
\bibliographystyle{IEEEbib}
\bibliography{strings,refs}

\clearpage

\end{document}